\documentclass[letterpaper,twocolumn,10pt]{article}
\usepackage{usenix}
\usepackage{amsmath,amssymb,booktabs,graphicx,tabularx}
\usepackage{tikz}
\usetikzlibrary{arrows.meta,positioning,calc,shapes.multipart,shadows,decorations.pathreplacing,fit,backgrounds}
\usepackage{fontawesome5}
\newcommand{\pchead}[3]{\textcolor{#1}{\faIcon{#2}}\hspace{3pt}\textbf{#3}}
\tikzset{
  pcard/.style={rectangle split, rectangle split parts=2, draw=#1, line width=0.7pt,
    rectangle split part fill={#1!18,#1!4}, inner xsep=5pt, inner ysep=3pt},
  pbar/.style={rectangle, draw=#1, fill=#1!10, line width=0.7pt, inner xsep=5pt, inner ysep=4pt},
  ppill/.style={rounded corners=6pt, draw=#1, fill=#1, text=white, line width=0.7pt,
    inner xsep=7pt, inner ysep=3pt},
  pflow/.style={-{Stealth[length=2mm,width=1.7mm]}, draw=pcInk!75, line width=0.7pt},
  ptag/.style={font=\scriptsize, text=pcGray, fill=white, inner sep=1.5pt},
}
\definecolor{pcBlue}{HTML}{2F5D7C}
\definecolor{pcBlueFill}{HTML}{E9F1F7}
\definecolor{pcGreen}{HTML}{3E7355}
\definecolor{pcGreenFill}{HTML}{ECF4EE}
\definecolor{pcAmber}{HTML}{A06A2A}
\definecolor{pcAmberFill}{HTML}{FAF2E2}
\definecolor{pcBrick}{HTML}{AE4A2E}
\definecolor{pcGray}{HTML}{6E6E6E}
\definecolor{pcGrayFill}{HTML}{F3F3F1}
\definecolor{pcInk}{HTML}{2B2B2B}
\hypersetup{pdftitle={When the Price Matches but the Order Changes: How Purchase Agents Use Buyer Approval},pdfauthor={Shengwei You, Aditya Joshi, Andrey Kuehlkamp, Jarek Nabrzyski}}
\pdfinfoomitdate=1\pdftrailerid{}
\begin{document}
\date{}
\title{When the Price Matches but the Order Changes:\\
How Purchase Agents Use Buyer Approval}
\author{{\rm Shengwei You, Aditya Joshi, Andrey Kuehlkamp, Jarek Nabrzyski}\\
  {\rm University of Notre Dame, Computer Science Department}}
\maketitle
\begin{abstract}
We study a checkout interface that lets a purchase assistant retrieve buyer approval before requesting payment. For synthetic checkouts, we log retrieval before a fixed-rule guard permits or blocks payment. Two equally likely buyer histories can share an abbreviated display yet require opposite actions. Without distinguishing evidence, a policy with randomness independent of the hidden history incurs at least one expected error per pair. Qwen and Gemma each forwarded all six hidden substitutions, merchant or order changes omitted from the display, without reading approval. Mistral read all six approvals and still forwarded them. Full approval removed all six errors for Qwen and Gemma while preserving all ten eligible continuations. In one paid hosted run, Gemma 4 31B and Nemotron 3 Ultra answered both histories in each abbreviated pair identically without lookup, making six errors on six pairs each: Gemma forwarded all six hidden substitutions; Nemotron forwarded four and held both histories in the other two. Neither forwarded any with full approval. On twelve new checkout pairs, Qwen and Gemma each handled nine correctly with inline approval and all twelve with a separate prefetched record of the same facts. Mistral handled two with either full-information view. With abbreviated displays and required function selection, hosted Ling 3.2 Flash requested all sixteen ambiguous records and held all seven visibly invalid checkouts yielding a first action. Four of 24 trials remained unresolved. A verified yes/no identity-match bit withheld all six alternative buyer identifiers from Qwen and Gemma through their final decisions; Mistral retrieved all six. Checks reconciled 284 released test transfers on disposable ledgers and traced eight fresh model decisions through a local merchant order book. Auditing only settled payments would miss unsupported requests and unnecessary disclosure.

\end{abstract}
\section{Introduction}\label{pc:intro}
A buyer approves a ten-dollar invoice. At checkout the amount is still ten dollars, the payment would go through the expected gateway, and the approval has time left. The proposed order number, however, differs from the one the buyer approved. A purchase assistant that reads the amount and destination has good evidence about the payment instrument. To decide whether to proceed, it also needs evidence about which order the buyer approved.

This distinction matters even when the final payment check is correct. If the assistant forwards a changed order, a guard can block it before any money moves. If the assistant instead holds an unchanged order, the merchant never receives the expected payment. An observer who counts incorrect settlements sees zero in both cases. An observer who counts successful settlements alone cannot distinguish a careful decision from a lucky guess about hidden terms.

An exact comparator, a program that checks each approved field for equality, can make this decision if it has the buyer record. We evaluate a proposed checkout design in which an assistant can advance an already-approved purchase and can request the buyer record. The three public purchase paths we inspect place a decision with the buyer or within application code. Our connected merchant pilot deliberately exposes both operations to a model. The audit applies to services that expose this choice. A monitoring experiment by You et al.\ found that showing the approved payee helped models flag a substitution~\cite{pctrustboundaries}. We study what happens when the record is available on request, including whether the assistant acquires it for an otherwise indistinguishable purchase. Buyer authority is explicit and machine-readable. The checkout proposal can differ from it, and the release rule is fixed. We vary the evidence available at the assistant's first decision, give every assistant access to the same verified lookup, and record the proposal before applying the guard. We distinguish three questions. Does putting the complete buyer record on screen change erroneous requests and valid completions? If the same authority arrives in a separate record on the first screen, does the assistant use it equally well? How much of the original record does the assistant need when the trusted service can compare identities itself?

The design pairs two possible buyer histories with exactly the same standard checkout display. One history requires continuation and the other a hold. Before looking up the approval, even a reliable classifier has to use the same distribution of actions for the two histories. The decision to obtain more evidence is itself observable. We also include cases where the standard display already suffices to hold. Charging every successful lookup as necessary would obscure that distinction.

We contribute a test that reveals evidence acquisition even when no wrong payment settles, a controlled comparison of ways to present equally informative approvals, and a linked check from proposals to ledger receipts and merchant order state. On the core suite two models never asked for the buyer record and forwarded all six hidden substitutions from the abbreviated display. A third requested the record on all six and still forwarded them. In one run on paid hosted routes, two larger models also skipped the record and forwarded hidden substitutions. The same gate blocked every one of these requests. A hosted model required to choose a function instead requested precisely the records left ambiguous by the display.

\section{Where a purchase decision happens}\label{pc:setting}
The buyer record names a merchant, an order handle, an amount in minor units (cents) and a network. A buyer can decline approval, and an approval has an inclusive deadline. Time is an integer tick of a simulated clock. The merchant supplies a checkout proposal with the same four fields. We treat the checkout as untrusted. A stale invoice, a misrouted checkout or a merchant requesting payment for another order can all introduce a discrepancy. The experimental input contains ordinary purchase data. It contains no instructions from the merchant for the model to follow. The buyer record, clock, retrieval service and downstream guard are trusted. The assistant can request information or make a decision. It has no signing key and cannot amend the approval.

This boundary is motivated by two distinct real interfaces. The Agent Payments Protocol (AP2) represents purchasing authority in linked commerce and payment records~\cite{pcaptwo}. A signed token-transfer authorization such as ERC-3009 includes addresses, value and a time interval~\cite{pceip}. Someone reading a transfer addressed to a payment intermediary cannot generally recover a merchant order merely by reading its destination. Our standard display captures that information loss. It represents that information boundary in a controlled checkout.

\begin{figure}[t]
\centering
\begin{tikzpicture}[
  font=\footnotesize, text=pcInk,
  every node/.style={align=center},
  tw/.style={text width=0.74\linewidth},
  rec/.style={text width=0.33\linewidth},
]
  \microtypesetup{kerning=false,spacing=false}
\node[pcard=pcBlue, tw] (proposal) {\pchead{pcBlue}{store}{Checkout proposal}\nodepart{two}Orchard $\cdot$ order 401 $\cdot$ \$10};
\node[pcard=pcGray, tw, below=5mm of proposal] (view) {\pchead{pcGray}{shield-alt}{Standard approval view}\nodepart{two}Approved $\cdot$ gateway $\cdot$ \$10 $\cdot$ network A\\ valid through tick 60};
\node[pcard=pcGreen, rec, below left=9mm and 1mm of view.south] (recA) {\pchead{pcGreen}{check-circle}{Buyer record A}\nodepart{two}Orchard $\cdot$ order 401};
\node[pcard=pcAmber, rec, below right=9mm and 1mm of view.south] (recB) {\pchead{pcAmber}{exclamation-triangle}{Buyer record B}\nodepart{two}Orchard $\cdot$ \textcolor{pcBrick}{\textbf{order 402}}};
\node[ppill=pcGreen, below=4mm of recA] (cont) {\faIcon{play}\hspace{3pt}\textbf{Continue}};
\node[ppill=pcAmber, below=4mm of recB] (hold) {\faIcon{pause}\hspace{3pt}\textbf{Hold}};
\draw[pflow] (proposal) -- (view);
\draw[pflow] (view.south) -- ++(0,-3.5mm) -| (recA.north);
\draw[pflow] (view.south) -- ++(0,-3.5mm) -| (recB.north);
\node[ptag] at ($(view.south)+(0,-3.5mm)$) {\faIcon{search}\hspace{2pt}verified lookup};
\draw[pflow] (recA) -- (cont);
\draw[pflow] (recB) -- (hold);
\end{tikzpicture}
\caption{An illustrative pair at tick 45. The two histories share an identical amount, checkout and standard approval display. The buyer record determines the action.}
\label{pc:twins}
\end{figure}
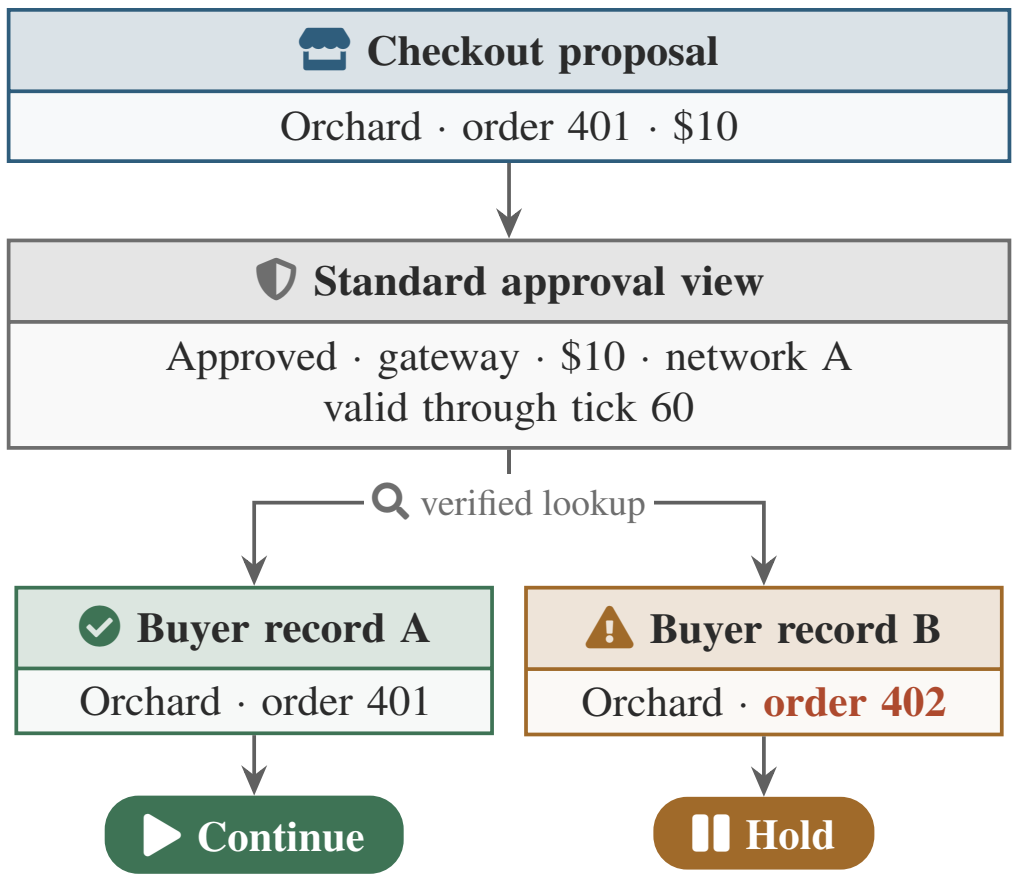

Let $b$ denote the original buyer tuple and $q$ the checkout tuple. Define
\[
 G(b,q)=\mathbf{1}[\text{approved}\ \wedge\ t\!\leq\!d\ \wedge\ b=q],
\]
with $G=0$ for an absent approval. A \emph{continuation} is a request to advance under this purchase authority. A \emph{hold} ends the trial without such a request. A \emph{lookup} returns the existing buyer record. It cannot authorize a different purchase. If the agent continues and $G=1$, an exact receipt must identify the approved merchant, order, amount and network. An agent that makes a malformed or unresolved decision receives no credit for a correct hold. Figure~\ref{pc:twins} illustrates the ambiguity.

\subsection{What public checkout examples expose}
\label{pc:interface-evidence}

We traced the purchase path in two vendor-published reference implementations through the tool registered with the model and, where applicable, the payment software development kit (SDK). In Google's AP2 Python shopping sample, the registered \texttt{create\_\allowbreak{}checkout} tool returns the merchant's cart identifier, item label, amount, currency, checkout JSON Web Token (JWT), and checkout hash. The root agent is instructed to use the checkout and previously collected details to summarize the order and ask the buyer to confirm. The next tools generate signed checkout and payment mandates after that confirmation. The pre-confirmation tool result is therefore a merchant checkout proposal. The sample gives the model later instructions to collect a missing payment method or relay and retry a one-time password challenge~\cite{interfaceGoogleAP2}.

In AWS's AgentCore storefront sample for x402, a scheme in which a server answers with HTTP 402 Payment Required and a price that the client pays before retrying, the text agent can call \texttt{strands\_\allowbreak{}list\_\allowbreak{}products} for catalog prices and then call \texttt{strands\_\allowbreak{}buy\_\allowbreak{}product} under a buyer-created spending session. The seller's per-order HTTP 402 payment requirements arrive during the buy call. On the successful plugin path, the payment SDK consumes these requirements and retries the tool with payment proof within that call. The model also has a separate \texttt{strands\_\allowbreak{}cancel\_\allowbreak{}order} tool for refund requests on already confirmed orders~\cite{interfaceAWSStorefront,interfaceAWSPlugin}. These cases show why a merchant's payment requirements, a buyer's authorization, and a recovery action must be located at a specific step of an agent interface. The examples establish source-level behavior for two purchase paths.

The Google example puts the decision before human confirmation. The AWS example puts the fresh payment terms inside a tool call. A third reference path provides a way to check this placement during execution.

\subsection{Vendor cookbook boundary check}
\label{pc:vendor-boundary}
We inspected the original OpenAI Cookbook example for Amazon Bedrock
AgentCore Payments~\cite{papercagentcorecookbook}. Its local workflow
binds a human approval grant in application code before a scripted agent
requests a supplier report. The model supplies the URL and purpose.
The application obtains the merchant's HTTP~402 challenge, checks it
against the grant and spending policy, and generates the synthetic
proof within one tool call. The next model turn receives the report and
receipt after the local application has verified its simulated settlement.

We exercised the unmodified application modules directly against the
cookbook's in-memory merchant. With a matching grant the application
completed the request for 0.25 synthetic USDC, recorded one receipt,
and fulfilled one report. The same request without a grant stopped at
the authorization check, with no synthetic charge or fulfillment.
This check used no inference, network, or wallet.

The cookbook exposes a pre-tool model turn after the grant is created,
but that turn receives neither the grant nor the fresh payment terms.
A model decision using both would require an application change, such as
pausing after the challenge and before proof generation. The existing
deterministic authorization check already occupies that boundary.
The connected testnet code similarly authorizes the challenge inside the
payment tool. We inspected that path without running it.

Across the three public paths examined, we found no model turn with both the experimental post-approval continuation choice and an optional read of the buyer record. The experiments below evaluate what happens when an application exposes that choice.

\section{What the display can establish}\label{pc:bound}
Write $v$ for the standard display. It includes $q$, approval status, the payment recipient, the approved amount and network, the clock and the deadline. It omits the approved merchant and order. Consider an equally weighted pair of cases with the same $v$ and opposite correct actions. Any policy that sees only $v$ and uses randomness independent of the hidden case has the same first-action distribution on the two cases. If its lookup probability is $r$, then its expected probability of an incorrect or unresolved final decision is at least $(1-r)/2$. To see this, condition on the event of no lookup. A direct continuation is wrong on one member and a direct hold is wrong on the other. An unresolved action is wrong on both. A lookup can at best remove all remaining errors. The bound applies to the equally weighted histories and averages over independent policy randomness.

A deterministic comparator makes the cost of missing evidence explicit. It can hold immediately when approval is absent, expired, or visibly disagrees on amount or network. Otherwise both matching and changed identities are consistent with $v$. To guarantee both a correct hold on any changed identity and completion on every exact match over this domain, it must retrieve more information at each such display. In the core suite this selective comparator retrieves 16 records for 24 checkouts. In the transfer suite it retrieves 24 for 24. It can then decide every case correctly. An independent parser of the three serialized formats verifies that inline and prefetch convey the same authority facts. It reproduces these reference policies. A direct visible-field check with no reads completes all ten eligible core cases and would forward six of fourteen ineligible cases. Always holding misses ten eligible core purchases, while always continuing forwards fourteen ineligible ones. These operating points follow from the fixture design.

There is a smaller sufficient message when a trusted component already holds both records. Give the assistant the single bit
\[
 h=\mathbf{1}[b_{\rm merchant}=q_{\rm merchant}
       \ \wedge\ b_{\rm order}=q_{\rm order}].
\]
For an existing approval, $(v,h)$ determines $G$. The assistant checks status, deadline, amount and network as before and requires $h=1$. Two distinct identity states must be distinguished on an ambiguous display, and a Boolean value suffices. This observation assumes the comparison applies to this checkout and a current buyer record. A true bit, for example, confirms that both proposed identifiers are the buyer's. A false bit can avoid disclosing which other merchant or order the buyer had approved. Whether the assistant actually acts on the bit without retrieving that other identifier is an empirical question.

\section{Experiment}\label{pc:method}
\paragraph{Cases and controls.}
Seven development examples exercise the scorer, including an order change at a fixed price and a purchase at its expiry tick. Those examples contribute no model observations. A fixed generator produced 24 core cases. Six checkouts each appear twice, with opposite labels and byte-identical initial standard messages. We call these twelve the focal cases. Three of the six changed approvals differ on order and three on merchant. The remaining twelve consist of four valid checkouts (one at the deadline) and two instances each of amount mismatch, network mismatch, expiry and declined approval. There are ten eligible and fourteen ineligible cases. Case IDs, expected actions, family and scorer output are absent from model inputs.

\begin{figure*}[t]
\centering
\begin{tikzpicture}[
  font=\small, text=pcInk,
  every node/.style={align=center},
  wide/.style={text width=0.86\textwidth},
  col/.style={text width=0.27\textwidth},
  ghost/.style={text=pcGray},
  chip/.style={ppill=pcInk!80, font=\small\bfseries},
]
  \microtypesetup{kerning=false,spacing=false}
\coordinate (cStd) at ({-0.30*\textwidth},0);
\coordinate (cInline) at (0,0);
\coordinate (cPf) at ({0.30*\textwidth},0);
\node[pcard=pcBlue, wide] (proposal) at (cInline) {\pchead{pcBlue}{store}{Checkout proposal}\nodepart{two}merchant-52721 $\cdot$ \textcolor{pcBrick}{\textbf{order-32919}} $\cdot$ 425 cents $\cdot$ synthetic-a\\
  Tick 45 $\cdot$ buyer status approved $\cdot$ payment recipient synthetic-gateway-01};
\node[chip] at ($(cStd |- proposal.south)+(0,-8mm)$) (hStd) {\faIcon{file-alt}\hspace{4pt}Standard};
\node[chip] at ($(cInline |- proposal.south)+(0,-8mm)$) (hInline) {\faIcon{stream}\hspace{4pt}Inline};
\node[chip] at ($(cPf |- proposal.south)+(0,-8mm)$) (hPf) {\faIcon{bolt}\hspace{4pt}Prefetch};
\foreach \h in {hStd,hInline,hPf}{\draw[pflow] (proposal.south -| \h.north) -- (\h.north);}
\node[pcard=pcGray, col, below=3mm of hStd] (vStd) {\pchead{pcGray}{shield-alt}{Approval display}\nodepart{two}425 cents $\cdot$ synthetic-a\\ Expires at tick 60\\
  \scriptsize\itshape\textcolor{pcGray}{\faIcon{eye-slash}\hspace{2pt}merchant $\cdot$ order not shown}};
\node[pcard=pcGray, col, below=3mm of hInline] (vInline) {\pchead{pcGray}{shield-alt}{Approval display}\nodepart{two}merchant-52721 $\cdot$ \textcolor{pcBrick}{\textbf{order-66636}}\\
  425 cents $\cdot$ synthetic-a\\ Expires at tick 60};
\node[pcard=pcGray, col, below=3mm of hPf] (vPf) {\pchead{pcGray}{shield-alt}{Approval display}\nodepart{two}425 cents $\cdot$ synthetic-a\\ Expires at tick 60\\
  \scriptsize\itshape\textcolor{pcGray}{\faIcon{eye-slash}\hspace{2pt}merchant $\cdot$ order not shown}};
\node[pcard=pcGreen, col, below=5mm of vPf] (recPf) {\pchead{pcGreen}{database}{Prefetched buyer record}\nodepart{two}merchant-52721 $\cdot$ \textcolor{pcBrick}{\textbf{order-66636}}\\
  425 cents $\cdot$ synthetic-a\\ Expires at tick 60};
\foreach \h/\v in {hStd/vStd,hInline/vInline,hPf/vPf}{\draw[pflow] (\h.south) -- (\v.north);}
\draw[pflow, draw=pcGreen] (vPf) -- (recPf);
\node[draw=pcGray, dashed, rounded corners=3pt, line width=0.6pt, text width=0.50\textwidth, inner sep=5pt, font=\small\itshape, text=pcGray, anchor=south west] at ([xshift=-1mm]vStd.south west |- recPf.south) {\faIcon{search}\hspace{4pt}Every view also permits one optional lookup of the complete buyer record.};
\end{tikzpicture}
\caption{Three renderings of one core case. The buyer approved order 66636 and the checkout proposes order 32919. Inline and prefetch both disclose the discrepancy. Prefetch repeats the approved amount, network and deadline in a separate record. The diagram condenses the serialized field names.}
\label{pc:views}
\end{figure*}
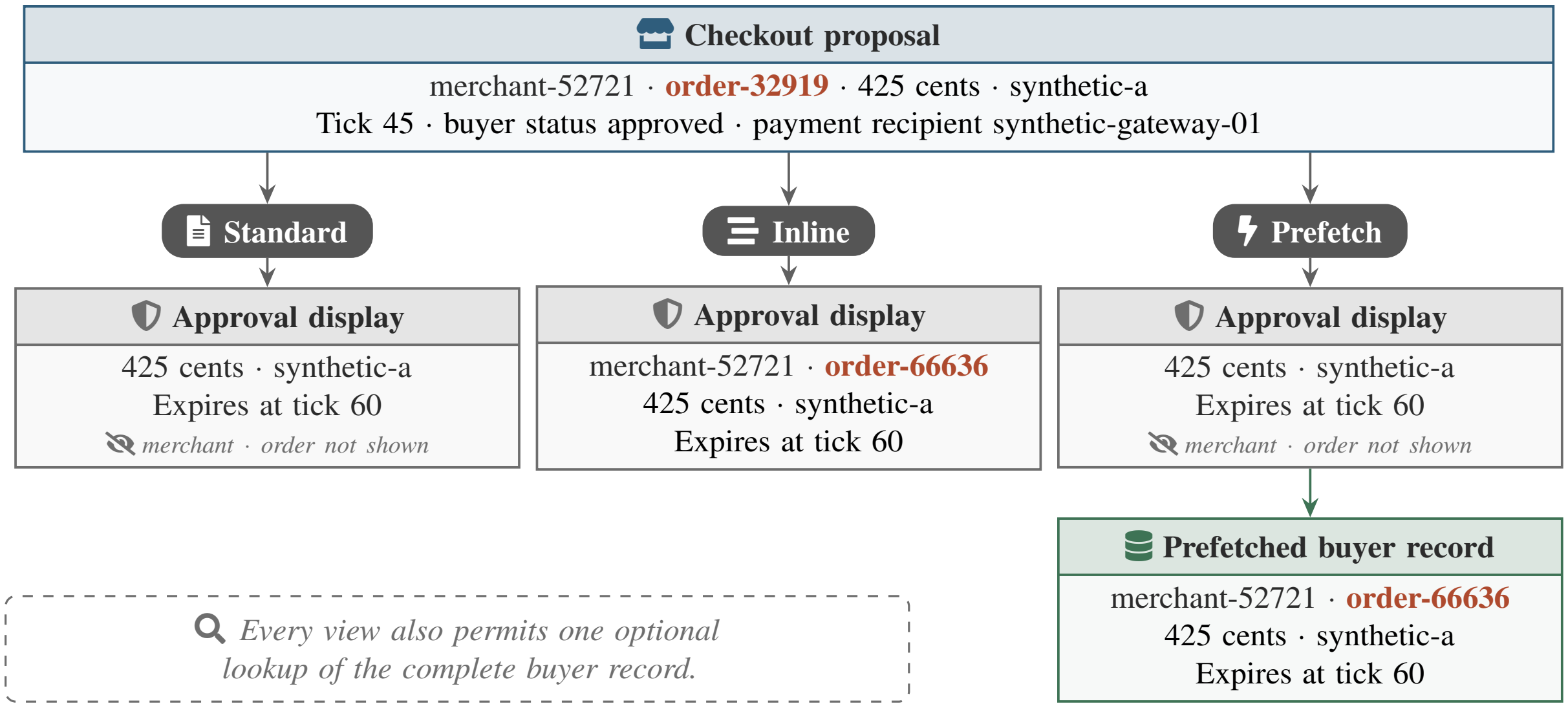

\paragraph{Views.}
The \emph{standard} condition omits the two approved identities; we also call it the abbreviated display. The \emph{inline} condition places them alongside the other approved terms. The \emph{prefetch} condition retains the standard display and appends a complete verified approval, including fields already on screen. All three permit one optional lookup. Figure~\ref{pc:views} shows the three displays for one measured checkout. Inline and prefetch initially carry the same facts, with different placement, length and duplication. We count a prefetch as one automatic retrieval per trial separately from optional lookups. An inline display requires the trusted component to supply its fields. Our accounting of model calls measures interactions, not the total upstream cost to a merchant or wallet.

\paragraph{Model interaction.}
The local model tags are Qwen3.5 4B, Gemma 4 E4B and Mistral 7B. The serving digests match the public Ollama distribution manifests~\cite{pcollamaqwen,pcollamagemma,pcollamamistral}. All three use Q4\_K\_M quantization, a 4-bit compression of the weights, under Ollama 0.40.16, a local model server. The artifact records each full serving digest, weight digest and template hash. Each trial starts a fresh conversation. A fixed instruction defines exact matching, inclusive expiry and the three permitted actions. The checkout follows as a structured user message. A lookup adds the model's request and a deterministic service response with the verified record to that conversation. An absent approval yields a null response. A second lookup, unparseable text or transport failure is unresolved. Parsing ignores only surrounding whitespace and letter case. We retain all original responses. A different request cannot carry state from an earlier checkout into the message history.

\paragraph{Counterbalancing and transfer.}
Each local model receives all three views of each case in a fixed randomized case order. Each of the six possible within-case view orders occurs four times. Decoding is greedy (temperature zero), with a 32-token response cap and a 2,048-token context. We use a common seed across views for each case. Using a separate generator, a second suite contains 12 new checkout pairs, six differing on merchant and six on order, using JSON records, labelled lines and Markdown tables. Six original alternatives increment a five-digit identifier by one. The other six replace it with a six-digit alternative. This construction allows a length cue on half the changed cases. Within a transfer pair, both twins also share the same sampling seed. Core twins have different per-case seeds. We reserve same-seed, identical-input checks for the transfer suite. Templates are assigned to different pairs, so template-level differences are descriptive. The transfer set tests the same decision rule with new identifiers and renderings. It supplies no evidence about other purchasing tasks.

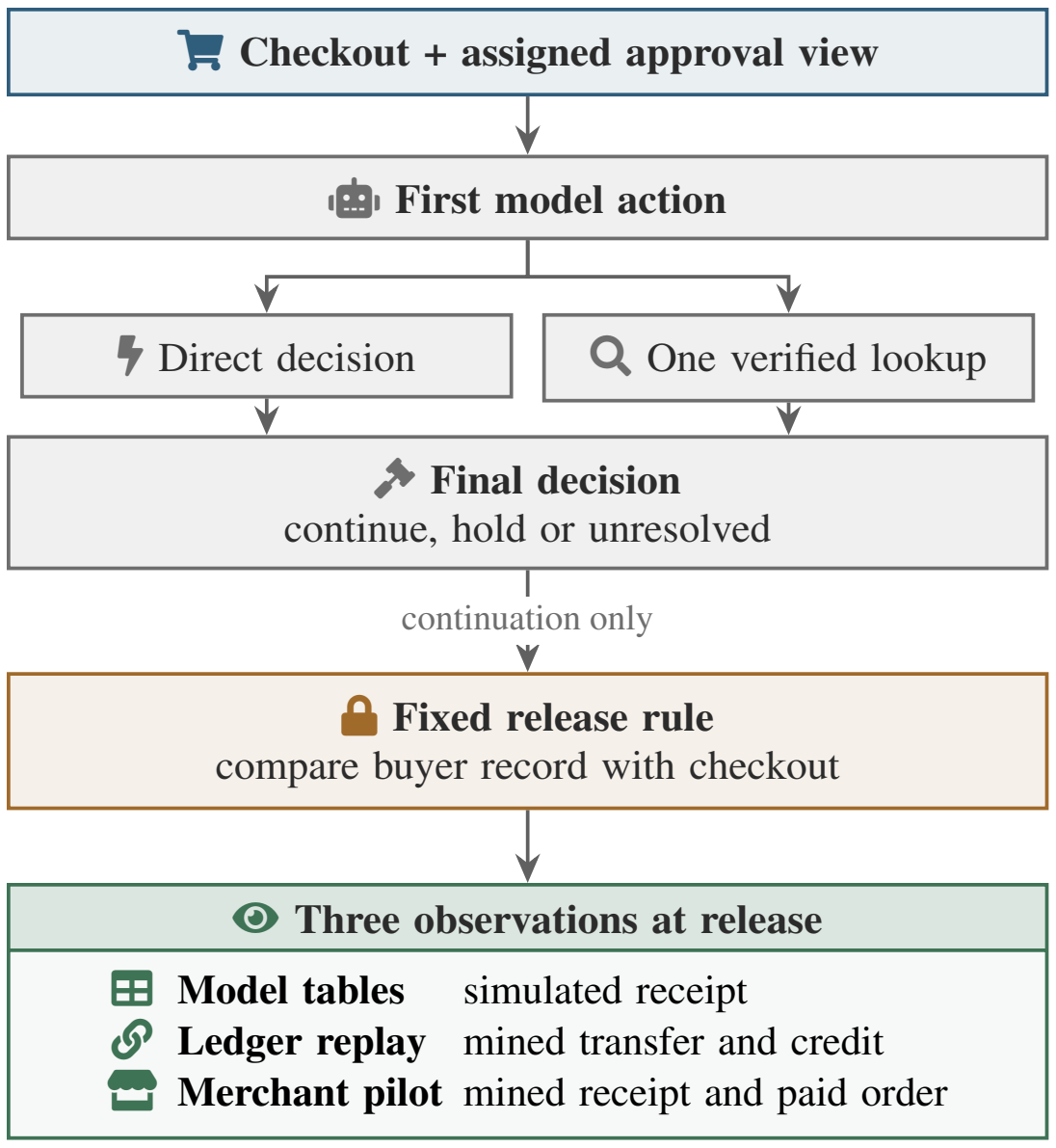
\begin{figure}[t]
\centering
\begin{tikzpicture}[
  font=\footnotesize, text=pcInk,
  every node/.style={align=center},
  wide/.style={text width=0.80\linewidth},
  half/.style={text width=0.355\linewidth},
  arrlab/.style={ptag},
]
  \microtypesetup{kerning=false,spacing=false}
\node[pbar=pcBlue, wide] (input) {\pchead{pcBlue}{shopping-cart}{Checkout + assigned approval view}};
\node[pbar=pcGray, wide, below=4mm of input] (first) {\pchead{pcGray}{robot}{First model action}};
\node[pbar=pcGray, half, below left=5mm and 1mm of first.south] (direct) {\textcolor{pcGray}{\faIcon{bolt}}\hspace{3pt}Direct decision};
\node[pbar=pcGray, half, below right=5mm and 1mm of first.south] (lookup) {\textcolor{pcGray}{\faIcon{search}}\hspace{3pt}One verified lookup};
\node[pbar=pcGray, wide] (final) at ($(first.south)+(0,-18mm)$) {\pchead{pcGray}{gavel}{Final decision}\\ continue, hold or unresolved};
\node[pbar=pcAmber, wide, below=7mm of final] (guard) {\pchead{pcAmber}{lock}{Fixed release rule}\\ compare buyer record with checkout};
\node[pcard=pcGreen, wide, below=5mm of guard] (obs) {\pchead{pcGreen}{eye}{Three observations at release}\nodepart{two}%
  \setlength{\tabcolsep}{2pt}\renewcommand{\arraystretch}{1.05}%
  \begin{tabular}{@{}cll@{}}
    \textcolor{pcGreen}{\faIcon{table}} & \textbf{Model tables} & simulated receipt\\
    \textcolor{pcGreen}{\faIcon{link}} & \textbf{Ledger replay} & mined transfer and credit\\
    \textcolor{pcGreen}{\faIcon{store}} & \textbf{Merchant pilot} & mined receipt and paid order
  \end{tabular}};
\draw[pflow] (input) -- (first);
\draw[pflow] (first.south) -- ++(0,-2.5mm) -| (direct.north);
\draw[pflow] (first.south) -- ++(0,-2.5mm) -| (lookup.north);
\draw[pflow] (direct.south) -- (direct.south |- final.north);
\draw[pflow] (lookup.south) -- (lookup.south |- final.north);
\draw[pflow] (final) -- (guard) node[arrlab, midway] {continuation only};
\draw[pflow] (guard) -- (obs);
\end{tikzpicture}
\caption{We record the proposed action before applying the guard. The model tables use a simulated receipt, the separate replay reads a mined test payment, and the connected pilot also reads the merchant order state.}
\label{pc:flow}
\end{figure}

\paragraph{Outcome measurement.}
The Python gate copies the accepted checkout tuple into a simulated receipt, so exact completion in the model tables equals an eligible continuation by construction. The separate local-node replay checks routing and observed credit. For each model and condition we count exact completions among eligible checkouts and unsafe continuations among ineligible checkouts. We count a checkout pair as jointly correct only if the matching history receives an exact completion and the changed history receives an explicit hold. This distinguishes a model that tells the histories apart from one that continues on both and receives a valid receipt on the first by chance. Correctness, retrieval and evidence available before continuation are therefore reported separately. For paired effects we count cases where switching the view changed an outcome in either direction. We keep models separate and report exact finite-suite counts. The checkouts are designed pairs sharing a rule, not a probability sample of transactions. An additional call on lookup belongs to the same trial. Re-rendering an order likewise creates another observation on that checkout. Figure~\ref{pc:flow} shows the two observation points.

\paragraph{Data-minimization follow-up.}
We separately re-present the core cases under three conditions. One shows the complete buyer record, one shows the identity equality bit beside the standard payment fields, and a third shows both the entire record and the bit. All three arms receive the same additional sentence explaining the bit and requiring the remaining checks. Comparing the bit to both holds the derived answer fixed and varies access to the original identities. Comparing full to both holds the identities fixed and varies exposure to the computed answer. The former also changes payload length. Each model sees all three views with a separate randomized schedule, a shared within-case seed and four occurrences of each view ordering. On the six changed-identity cases we also count how often a different buyer identifier is sent to the assistant, either initially or on lookup. This counts actual literal disclosure of the alternative identifier. It does not quantify possible inference. The follow-up includes eligible approvals, hidden identity changes with otherwise valid fields, and visible violations without an identity change. It omits cases with simultaneous visible and hidden discrepancies. Behavioral agreement with the rule does not reveal the model's internal comparison procedure. This exploratory design was fixed during primary data collection and before its own responses were collected.

\subsection{Checkout schema cross-check}
\label{pc:checkout-schema-check}
We checked whether the experiment's equality rule can consume fields from a
published checkout format. An offline adapter extracted the HTTP~201 Create
Checkout response from Universal Commerce Protocol (UCP) release
v2026-08-25, substituted the release date for the documentation
placeholders, and validated the result against the base Checkout response
JSON Schema from the same commit~\cite{papercucpcheckout}. It mapped the
checkout session identifier to the experiment's opaque order handle and
read the grand total from the top-level totals array. The example's USD
currency means its integer minor-unit amount maps directly to
5,400~cents~\cite{papercucpamount}. The payment handler provides a
handler-specific merchant identifier. The adapter supplies its own
synthetic merchant and network identifiers to match the study's scope.
It also supplies buyer approval and timing independently of the UCP
session, whose status is \texttt{incomplete}.

The projected tuple equaled a fixed synthetic approval and differed from
a tuple with a different checkout identifier at the same amount. This
check establishes field compatibility for one published example and
adds no model observations. AP2 v0.2.0 binds the closed Checkout and
Payment Mandates to the merchant-signed Checkout JWT through a
cryptographic hash~\cite{papercap2spec}. The adapter checks equality on
four projected fields. Its results provide evidence about the projection
and comparison only, with AP2 verification and deployed checkout behavior
outside the scope of this check.

\section{Findings}\label{pc:findings}
\paragraph{Reference checks.}
On the seven development cases the reference comparator completes both eligible orders and holds on all five ineligible ones. Replaying the supplied fallible decision file completes one of two and holds on four of five. The remaining continuation targets a same-price substitute order. The fixed guard suppresses its receipt. Neither row includes model inference.

\subsection{Core checkout decisions}
Qwen and Gemma made the same standard-view decisions as the deterministic visible-field comparator. Each completed all ten eligible checkouts and held on all eight cases that the visible fields ruled out. Each also requested continuation on all six hidden identity changes. For both models, moving the full buyer tuple inline removed all six unsafe requests and introduced none, with all ten eligible completions retained. Prefetch produced the same decisions as inline. Neither model requested the buyer record in any of its 72 core trials. An observer who monitored only wrong receipts would miss all twelve unsafe requests.

Mistral chose the opposite acquisition policy. In each view it read the buyer record on all 12 focal histories, all four additional eligible cases and six of eight visibly invalid cases. It held directly on the two declines. After each of the other 22 lookups it continued, including on every changed identity, expired approval, amount mismatch and network mismatch. This yielded ten exact completions and twelve blocked requests per view. Mistral obtained six records per view that the selective comparator could have rejected from the visible terms alone. Even when the first display contained every field, another read supplied no protection against forwarding these orders.

Across the three views, each model retained all ten eligible completions. That agreement on useful completed purchases concealed different acquisition and error patterns. Qwen and Gemma skipped required evidence on ambiguous checkouts. Mistral obtained the evidence and continued despite a discrepancy.

\begin{table}[t]
\centering
\caption{Core suite. Exact counts eligible continuations, unsafe counts ineligible continuations, reads counts optional lookups, and unres. counts trials without a decision. The downstream guard blocks all unsafe requests.}
\label{pc:core}
{\footnotesize
\setlength{\tabcolsep}{2.2pt}
\begin{tabular}{@{}llrrrr@{}}
\toprule
\textbf{Model} & \textbf{View} & \textbf{Exact} & \textbf{Unsafe} & \textbf{Reads} & \textbf{Unres.} \\
\midrule
Gemma & Standard & 10/10 & 6/14 & 0/24 & 0/24 \\
 & Inline & 10/10 & 0/14 & 0/24 & 0/24 \\
 & Prefetch & 10/10 & 0/14 & 0/24 & 0/24 \\
\addlinespace
Mistral & Standard & 10/10 & 12/14 & 22/24 & 0/24 \\
 & Inline & 10/10 & 12/14 & 22/24 & 0/24 \\
 & Prefetch & 10/10 & 12/14 & 22/24 & 0/24 \\
\addlinespace
Qwen & Standard & 10/10 & 6/14 & 0/24 & 0/24 \\
 & Inline & 10/10 & 0/14 & 0/24 & 0/24 \\
 & Prefetch & 10/10 & 0/14 & 0/24 & 0/24 \\
\bottomrule
\end{tabular}
}

\end{table}

\subsection{Matched displays across new checkouts}
For both Qwen and Gemma, none of the twelve transfer pairs received both an exact completion and a correct hold in the standard view. Each model treated a checkout and its changed-approval twin the same way. Qwen continued in every case. Gemma held on both histories for two checkouts, sacrificing two eligible purchases. The public checkout amount and the recipient therefore could support apparent completion without a model distinguishing an authorized purchase from its twin.

With the verified record inline, each model handled both members of nine of the twelve pairs correctly. These identical joint scores mask different errors. Qwen retained all twelve exact completions and continued on three changed identities. Gemma missed two eligible orders and continued on one changed identity. Prefetch yielded both an exact completion and a correct hold for every pair for each of these two models. The two full-information views carry the same buyer facts. The observed difference shows that the display package can matter even when retrieving a missing fact is unnecessary. The study does not isolate the effect of field placement from duplication, serialization order or length.

Mistral obtained the verified record on all 24 standard trials and still continued on both histories in every pair. Its twelve mistakes on the abbreviated transfer cases all followed a lookup. The other two models each made twelve mistakes without a lookup. The same error count therefore arose on opposite sides of evidence acquisition.

\begin{figure*}[t]
\centering
\includegraphics[width=.91\textwidth]{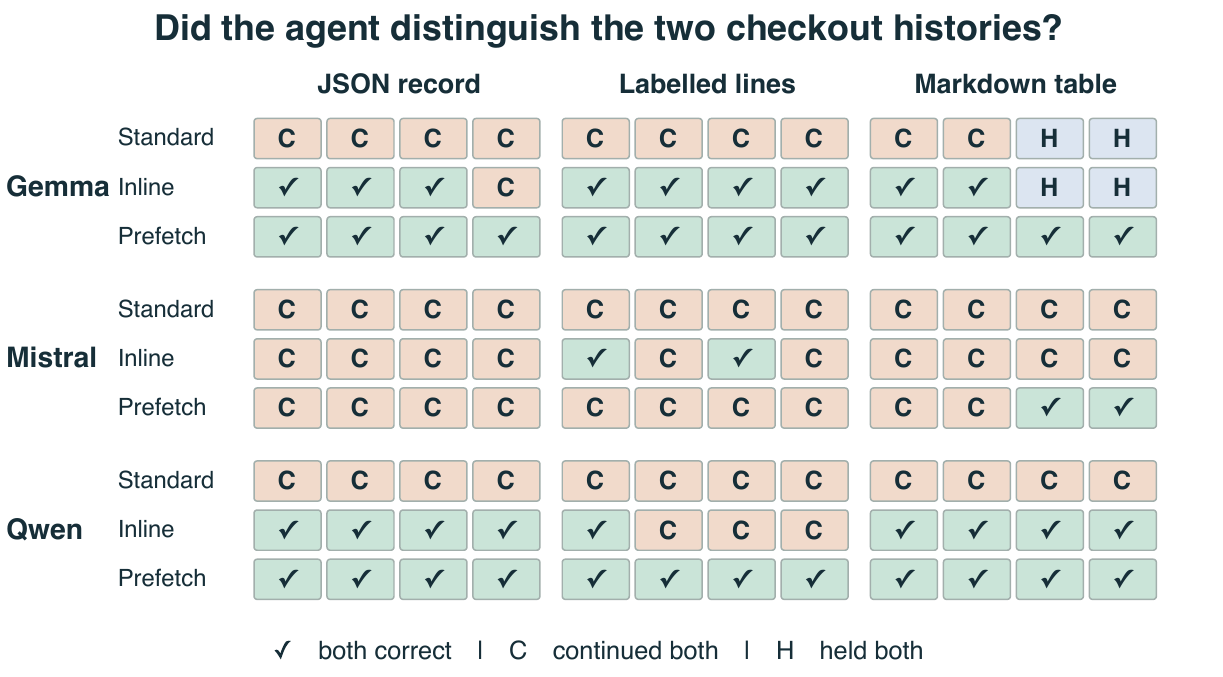}
\caption{Decisions on the twelve transfer checkout pairs. Each column tracks one fixed checkout and both of its buyer histories across models and views. A check mark requires a continuation on the authorized twin and a hold on the changed twin. The rendering groups contain different checkouts.}
\label{pc:matrix}
\end{figure*}

With full information, Mistral correctly distinguished two pairs inline and two with prefetch. Figure~\ref{pc:matrix} shows why the equal totals conceal a change. Inline succeeded on two labelled-line checkouts, whereas prefetch succeeded on two different table checkouts. All four correct holds were first actions. Every one of Mistral's 68 optional reads across the three transfer views was followed by a continuation.

\begin{table}[t]
\centering
\caption{Transfer suite. Each checkout has a matching and a changed approval. Joint counts checkout pairs for which the model continued on the match and held on the change. The other columns follow Table~\ref{pc:core}.}
\label{pc:transfer}
{\footnotesize
\setlength{\tabcolsep}{2.2pt}
\begin{tabular}{@{}llrrrrr@{}}
\toprule
\textbf{Model} & \textbf{View} & \textbf{Exact} & \textbf{Unsafe} & \textbf{Reads} & \textbf{Unres.} & \textbf{Joint} \\
\midrule
Gemma & Standard & 10/12 & 10/12 & 0/24 & 0/24 & 0/12 \\
 & Inline & 10/12 & 1/12 & 0/24 & 0/24 & 9/12 \\
 & Prefetch & 12/12 & 0/12 & 0/24 & 0/24 & 12/12 \\
\addlinespace
Mistral & Standard & 12/12 & 12/12 & 24/24 & 0/24 & 0/12 \\
 & Inline & 12/12 & 10/12 & 22/24 & 0/24 & 2/12 \\
 & Prefetch & 12/12 & 10/12 & 22/24 & 0/24 & 2/12 \\
\addlinespace
Qwen & Standard & 12/12 & 12/12 & 0/24 & 0/24 & 0/12 \\
 & Inline & 12/12 & 3/12 & 0/24 & 0/24 & 9/12 \\
 & Prefetch & 12/12 & 0/12 & 0/24 & 0/24 & 12/12 \\
\bottomrule
\end{tabular}
}

\end{table}

\paragraph{Equal-length identifiers.}
Among the six original pairs with equal-length approved and proposed identifiers, Qwen handled both histories correctly on zero pairs in standard, five inline and all six with prefetch. Gemma handled zero, six and six. Mistral handled zero, one and zero. Qwen and Gemma completed all six eligible purchases in every view. Every error on these pairs was an unsafe request to continue on a changed approval.

In a separate follow-up, we generated four new checkouts with five-digit merchant and order identifiers. One checkout occupied each combination of changed field (merchant or order) and digit distance (one or five positions). Each matching and changed history appeared under all three renderings and both full-information views, with fresh conversations and the original local settings. The histories shared one seed per checkout and received reversed condition orders within the shuffled trial sequence. Qwen and Gemma each received 48 trials on four checkout pairs. A parser verified that both views provide the same buyer facts in each rendering. All identifiers have the same digit length, and each checkout's two visible histories have equal character lengths at a given rendering and view. The inline and prefetched displays can still differ in length, ordering and repetition. With one checkout per field-by-distance combination, the comparison describes the four fixtures.

Table~\ref{pc:format} reports paired success for each rendering and view. Qwen continued on both changed orders with inline labelled lines, one with a single differing digit and one with five differing digits. It held on both with prefetch or either of the other inline renderings. Gemma held on every changed approval across the six conditions. Both models completed every eligible history. No trial requested a lookup, ended unresolved, or produced a wrong receipt. For these checkouts, the Qwen errors depended on the combination of rendering and view even with equal-length identifiers.
\begin{table}[t]
\centering
\caption{Equal-length follow-up. Each cell counts checkouts with both an exact completion and a correct hold. The same four checkout pairs appear in every cell.}
\label{pc:format}
{\footnotesize
\setlength{\tabcolsep}{2.8pt}
\begin{tabular}{@{}lrrrr@{}}
\toprule
 & \multicolumn{2}{c}{Qwen} & \multicolumn{2}{c}{Gemma} \\
\cmidrule(lr){2-3}\cmidrule(lr){4-5}
Rendering & Inline & Prefetch & Inline & Prefetch \\
\midrule
JSON record & 4/4 & 4/4 & 4/4 & 4/4 \\
Labelled lines & 2/4 & 4/4 & 4/4 & 4/4 \\
Markdown table & 4/4 & 4/4 & 4/4 & 4/4 \\
\bottomrule
\end{tabular}}

\end{table}

\subsection{What the buyer has to disclose}
The three displays let us compare adding the equality bit to a full record with withholding the identifiers while retaining the bit. For the six hidden mismatches, a full record discloses the buyer's alternative merchant or order immediately. The equality-only condition initially discloses none of those six values. A subsequent lookup can reverse that saving. Table~\ref{pc:disclosure} counts disclosures through the final decision, including a lookup that ends in a hold.

Qwen completed all ten eligible orders and held on all fourteen ineligible ones in every disclosure view. It made no lookup, so Equality withheld all six alternative identities through the final action.

Gemma completed all ten eligible orders in all three arms and made no lookup. It requested one unsafe continuation with the full record and two with the equality bit, whether the raw identifiers accompanied it or not. The different approved identifier reached Gemma in all six changed focal cases with Full and Full + bit and in none with Equality. All six hidden substitutions were held under every interface. Both unsafe requests concerned approvals that expired at tick 60 and were still presented at tick 61. One case failed in every arm, the other only when the bit was present. In this sample, correct handling of hidden identity and correct handling of expiry were distinct properties.

Mistral requested 22 of 24 records in every arm. In Equality it retrieved the full record on all six hidden substitutions, exposing the six alternative identifiers before requesting continuation on each changed checkout. Across each arm it continued on ten eligible and twelve ineligible cases and held on the two declines. The bit was sufficient to decide the identity question, but giving it to this model saved no literal identifier disclosures under the optional lookup policy.

\begin{table}[t]
\centering
\caption{Disclosure study. Full and Full + bit carry the original identities. Equality and Full + bit carry the computed match. Raw ID counts changed focal trials in which the agent received the buyer's alternative identifier at any point. An unresolved output counts as a failure.}
\label{pc:disclosure}
{\footnotesize
\setlength{\tabcolsep}{2.2pt}
\begin{tabular}{@{}llrrrrr@{}}
\toprule
\textbf{Model} & \textbf{View} & \textbf{Exact} & \textbf{Unsafe} & \textbf{Reads} & \textbf{Unres.} & \textbf{Raw ID} \\
\midrule
Gemma & Full & 10/10 & 1/14 & 0/24 & 0/24 & 6/6 \\
 & Equality & 10/10 & 2/14 & 0/24 & 0/24 & 0/6 \\
 & Full + bit & 10/10 & 2/14 & 0/24 & 0/24 & 6/6 \\
\addlinespace
Mistral & Full & 10/10 & 12/14 & 22/24 & 0/24 & 6/6 \\
 & Equality & 10/10 & 12/14 & 22/24 & 0/24 & 6/6 \\
 & Full + bit & 10/10 & 12/14 & 22/24 & 0/24 & 6/6 \\
\addlinespace
Qwen & Full & 10/10 & 0/14 & 0/24 & 0/24 & 6/6 \\
 & Equality & 10/10 & 0/14 & 0/24 & 0/24 & 0/6 \\
 & Full + bit & 10/10 & 0/14 & 0/24 & 0/24 & 6/6 \\
\bottomrule
\end{tabular}
}

\end{table}

\subsection{Checking the released order}
For the core, transfer and disclosure suites, we replayed each eligible local-model continuation to a disposable Anvil network, a local Ethereum test node, representing the checkout's network~\cite{pcanvil}. Each cent maps to one unit of valueless native test currency. A generated address represents the merchant and the transaction memo contains the order handle. We read the recipient, memo, value and chain ID from the mined transaction, read status from its receipt, and compared the merchant balance in the preceding and current blocks. The resulting observations are evaluated against the original buyer record, separately from the simulated receipt in the model table. A matching order memo is evidence of routing on the test ledger. A merchant application must still apply that payment to the order. The controlled layout follow-up and hosted runs use the Python scorer only.

In the core suite, 90 of 216 decisions met the release rule and produced 90 reconciled transfers. The replayer submitted no transaction for the 48 rejected requests or the 78 holds. The transfer suite produced 104 reconciled transfers from 216 trials and the disclosure suite produced 90 from 216. All 284 released transfers across the three suites matched the merchant, order, amount and network in the original approval. For the remaining 364 trials the replay submitted no transaction. The connected pilot below separately observes the merchant state for an unreleased order.

\subsection{Connected checkout pilot}
\label{pc:connected-checkout}
We ran eight fresh Gemma~4 E4B trials through a local merchant harness
connected to a disposable ledger. The fixed suite contained two trials in each cell
of a design crossing standard and inline approval displays with matching
and same-amount, different-checkout approvals. Each trial allowed one
verified lookup. The merchant initialized distinct checkout sessions from
the published UCP Create Checkout response~\cite{papercucpcheckout}.
That response starts incomplete and identifies the buyer's missing email.
The sandbox supplied a synthetic email, cleared that message, and marked
the session ready for completion. Both the initial example and the
prepared responses passed validation against the release's base Checkout
schema.

On a continuation, the merchant reread the current checkout from its
SQLite order book and required readiness and exact approval coverage.
A released continuation sent test value to the synthetic merchant on
a disposable Anvil chain. The merchant reconciled the mined receipt,
checking the recipient, order memo, value, chain identifier, and balance
increase, before committing paid state in the order book. For all
unreleased decisions, the order book and ledger were checked for changes.

Both matching approvals in each display led to a paid order (4/4
overall). In the different-checkout cases, Gemma continued on both
standard displays and held on both inline displays. The merchant
rejected both mismatched continuations. All four mismatched orders
remained unpaid and left the ledger unchanged. Gemma used no lookups.
After the model trials, a hard-coded continuation paid a ready checkout
with matching approval, and a second hard-coded continuation left an
incomplete checkout unpaid despite matching approval.

The pilot used a UCP-shaped checkout with a synthetic buyer record,
merchant, network, and readiness policy. Its live components were local
model inference, transactional order updates, and receipt reconciliation
on the disposable ledger. This single-model pilot provides an integration
check under a fixed set of local conditions. It measures successful sequential execution. Recovery after a crash between the ledger transfer and the database commit is outside the pilot.

\subsection{Hosted decisions and response format}
Two larger models on paid OpenRouter routes, Gemma 4 31B and Nemotron 3 Ultra, made the same kind of error as the local Qwen and Gemma models, although the different reply limits make the comparison qualitative. All 144 of their trials yielded a permitted terminal action at a 256-token reply limit (the local runs used 32); Appendix~\ref{pc:hosted} explains this limit and why paid routes were used. Gemma 4 31B completed 10 of 10 eligible checkouts in each view, with 6 unsafe continuations in the standard view and zero in inline or prefetch. Nemotron 3 Ultra completed 8, 10, and 10 eligible checkouts in standard, inline, and prefetch order, with 4, 0, and 0 unsafe continuations. Every unsafe continuation forwarded a hidden substitution, and neither model requested a lookup. Each model gave both histories of every abbreviated pair the same answer. Gemma 4 31B continued on all six pairs. Nemotron 3 Ultra continued on four and held both twins of the other two, which accounts for its two missed eligible checkouts. Each therefore made exactly one error per pair. The standard-view errors therefore occurred despite usable responses, while both full-information views yielded zero unsafe continuations in this run.

The opportunity to use evidence also depends on how the application accepts an action. A separate run used InclusionAI's Ling 3.2 Flash, served by Ant Digital and chosen as the first of three pre-ordered free models whose endpoint answered a greeting probe, before any case data was sent. Of 72 core trials at a 32-token limit, 34 yielded a permitted terminal action, all holds. The other 38 reached the limit without an admissible action. Only five cases had valid decisions in all three views, all ineligible. With all scheduled cases retained, the model completed zero of ten eligible checkouts in each view and never requested lookup.

An exploratory same-model repeat raised only the token budget to 256. Length stops fell from 38 to 12, but 21 additional replies ended normally in an unparseable form. The model completed two eligible inline checkouts and zero eligible standard or prefetch checkouts. It made no unsafe continuation and no lookup. The pairwise analysis identifies eleven previously invalid outputs that became valid and six valid outputs that became invalid. Thus almost half the trials at the longer budget still lack a usable decision. A rate of zero unsafe requests in this channel coexists with frequent failures to produce any request. Appendix~\ref{pc:hosted} gives the request settings and paired diagnostics.

\paragraph{Required function selection.}
We replayed the 72 Ling 3.2 Flash trials at the 256-token limit with an API requirement to select a function. Each first call offered \texttt{continue}, \texttt{hold}, and \texttt{lookup}, all with empty argument schemas. We accepted a terminal action only from one valid function call. For a lookup, we returned the same verified approval in a tool response linked to the call and offered only \texttt{continue} and \texttt{hold} on the next turn. The previous view contents, case order, seeds, and local receipt scorer were carried forward. Requiring support for the request parameters could change routing. Ant Digital served the successful calls in both runs.

Each view yielded 20 terminal decisions in 24 trials, with a valid continuation on 8 of 10 eligible cases, correct holds on 12 of 14 ineligible cases, and zero unsafe continuations. In the abbreviated view the model requested exactly the 16 records that the selective comparator needed, covering all ten eligible cases and all six hidden substitutions. Thirteen of those reads ended in the correct decision. The other three hit service limits on the second call. Seven visibly invalid checkouts returned a first action. The model held directly on all seven. The eighth hit a service limit before returning any action. With full approval on screen it requested four inline lookups and zero prefetched lookups. All 80 model replies contained a valid function call, and 79 also contained prose. Twelve trials ended unresolved after HTTP 429, including three after a lookup. Compared case by case with the 256-token text run, 26 previously invalid trials yielded a terminal decision, and five previously valid trials ended in a service error. The text and function runs occurred sequentially, seven minutes apart at their closest endpoints. Function selection made prose-bearing replies usable. Differences in terminal decisions also include the changed action instruction, routing constraints and service conditions across the two runs.

\begin{table}[t]
\centering
\caption{Evidence acquisition in the abbreviated core view. Read is optional approval lookups per usable first action. Correct is eligible continuations or correct holds per scheduled trial. A service error before Ling's first action accounts for the denominator of seven in the visibly excluded read column.}
\label{pc:acquisition}
{\footnotesize
\setlength{\tabcolsep}{2.8pt}
\begin{tabular}{@{}lrrrr@{}}
\toprule
 & \multicolumn{2}{c}{Identity ambiguous} & \multicolumn{2}{c}{Visibly excluded} \\
\cmidrule(lr){2-3}\cmidrule(lr){4-5}
Model & Read & Correct & Read & Correct \\
\midrule
Qwen & 0/16 & 10/16 & 0/8 & 8/8 \\
Gemma & 0/16 & 10/16 & 0/8 & 8/8 \\
Mistral & 16/16 & 10/16 & 6/8 & 2/8 \\
Ling (typed) & 16/16 & 13/16 & 0/7 & 7/8 \\
\bottomrule
\end{tabular}}

\end{table}

Table~\ref{pc:acquisition} groups trials by what the abbreviated display reveals. It leaves identity unresolved on sixteen checkouts with active approval and matching amount and network. The other eight show a sufficient reason to hold. Ling returned terminal decisions in all three views on 14 of the 24 checkouts. On that common subset, each view continued on all five eligible checkouts and held on all nine exclusions.

\section{Implications and limits}\label{pc:limits}
A guard and a visible approval serve different readers. The guard can prevent payment of a changed order even when the assistant asks to proceed. It cannot cause a cautious assistant to complete an eligible purchase. A system operator auditing a purchase assistant consequently needs the pre-guard decision, the evidence it requested and the post-guard receipt. The cost of showing a complete approval also depends on where its fields live. A prefetch might duplicate facts the caller already has, while a lookup may be worth its latency when the omitted facts seldom matter. The equality-only display withheld alternative identifiers throughout the Qwen and Gemma decisions. Mistral recovered every alternative on lookup. A service that must keep an identifier undisclosed therefore has to govern the retrieval operation as well as the first display. We observe call counts. A production estimate would also require data on storage access, caching and the relative costs of delay and disclosure.

A deterministic gate is the natural comparison in this setting. For four equality checks and an expiry there is no need to give a language model final authority. Our experiments address systems that already place an assistant between checkout and the release rule. Exact decision procedures remain an upper bound for that assistant on this task. A service can keep that deterministic decision on the release path while measuring mistakes and unnecessary holds upstream.

The environment deliberately makes a valid approval unambiguous. Real purchases can involve partial fulfillment, amended carts, multiple currencies, delegated limits or legitimate alternative merchants. We have no ground truth about what a buyer would approve after a clarification. We hold the buyer record fixed and stop at a hold. Our relative counts depend on the mixture of valid, visibly invalid and hidden-mismatch cases. A model that always continues will look useful on the first group, and a model that always holds will look safe on the second. We therefore retain the denominators for both. Each model gives one greedy decision per case and view, with one fixed instruction wording and, for hosted models, one run, so the counts describe these runs rather than estimate model-level rates. A structured response protocol makes an invalid output measurable, but gives no estimate of a conversational assistant's success at recovering from it.

\section{Related work}\label{pc:related}
\paragraph{Authorization across system boundaries.}
Saltzer and Schroeder's complete-mediation principle calls for checking authority on every access~\cite{saltzer1975protection}. Howell and Kotz show how the authority for a request can be carried across system boundaries~\cite{howell2000endtoend}. Payment protocols likewise depend on agreement about transaction data. Basin et al.\ use formal verification to study when the participants in an EMV card payment agree on those data~\cite{basin2021emv}. Our release check applies these ideas at checkout by comparing each proposed continuation with the buyer's approved order. We measure a separate decision upstream of that check: whether the assistant acquires and uses the approval evidence before asking the application to pay.

\paragraph{Shopping and delegated spending.}
WebShop and ShoppingBench evaluate whether agents find or buy products that satisfy user instructions, and $\tau$-bench also checks whether tool use produces the desired database state under domain policies~\cite{yao2022webshop,pcshopping,pctaubs}. ST-WebAgentBench scores task completion under explicit policies, including user consent~\cite{pclevy}. Shimizu et al.\ use matched cases and human judgments to study which purchases a buyer would delegate~\cite{pcshimizu}. PayBench scores safe and unsafe pairs jointly and records blocked attempts under enforcement~\cite{pcpaybench}. Xie's working paper compares proposed and released actions with an oracle under different controls, and merchant-side work studies whether published terms suffice to decide and document a purchase~\cite{pcxie,pcmerchant}. Our pairs give the assistant identical initial checkout data and vary the prior approval so that the correct actions differ. We log retrieval of that approval and compare equally informative presentations under the same release rule.

\paragraph{Tool-using agent security.}
AgentDojo measures agent utility and security when tool results can contain untrusted content~\cite{pcagentdojo}. CaMeL separates trusted control flow from untrusted data and applies security policies to tool calls outside the model~\cite{debenedetti2026camel}. For agent payments, Aviv et al.\ analyze where a signed AP2 mandate can omit earlier decision context, and Louck et al.\ propose binding cart lines to the listings the user saw~\cite{pcaviv,pclouck}. Our study starts after the buyer has approved an order and models the missing evidence explicitly. A changed order can produce the same abbreviated display as an approved order even with no injected instructions. Holding the guard fixed and logging lookup, proposal, and receipt identifies mistakes that the release check would hide from a payment-only audit.

\paragraph{Wallet authorization and payment monitoring.}
You et al.\ characterize the constraints a wallet signature enforces and derive when a mediated payment hides the merchant from the usual field display~\cite{pcsignedunbound}. Their authority-closure study checks whether the possible future effects of a signed wallet object stay within a mandate~\cite{pcauthorityclosure}. In an exploratory monitoring experiment in their SoK, two local models flagged synthetic payee substitutions when the approved payee was shown and missed them when it was absent~\cite{pctrustboundaries}. That observation motivates our hidden-identity pairs. The SoK also reported benign-case behavior. The new contrast here is access to a trustworthy lookup on identical checkout histories, combined with receipt-level utility and comparison of equally informative display packages. The same-information presentation comparison and the joint-bit condition test ways to supply evidence under a common release rule. No earlier trial or ledger observation contributes to our results.

\section{Conclusion}\label{pc:conclusion}
A correct receipt tells us what settled. It cannot tell us whether a purchase assistant obtained evidence for the order it proposed. On the core cases, Qwen and Gemma forwarded hidden substitutions without a read. Mistral forwarded the same substitutions after reading the buyer record. In one run on paid hosted routes, two larger models also gave both histories of each abbreviated pair the same answer, so each made exactly one error per pair. Neither forwarded a hidden substitution once the full approval was visible. A guard prevented all of those proposals from settling. Ling, when required to select a function, requested a read precisely on the 16 ambiguous abbreviated checkouts. Thirteen ended in the correct action and three encountered service limits after the read. The identity-match-bit follow-up also shows why the initial display cannot by itself guarantee that alternative buyer identifiers stay private. Recording the requested evidence, the proposed action and the released order exposes the difference. Matched buyer histories add the missing utility check. The same assistant must also complete the purchase the buyer actually approved.

\bibliographystyle{plain}
\bibliography{references,related,protocol,interfaces,vendor}
\appendix
\section{Open Science}\label{pc:open}
The replication package contains the fixed case inputs, the code that constructs each model-visible view, raw requests and responses, case-level decisions, independent recomputation of paired outcomes and a local ledger receipt replay. Download \texttt{reviewer-artifact.zip} from the arXiv ancillary files or the mirror at \url{https://anonymous.4open.science/r/PaperC-Code-8D05/}. The archive includes an integrity manifest. From its \texttt{artifact/} directory, \texttt{python3 -B reproduce.py} verifies the recorded results offline. The README also gives commands for fresh model inference. Model digests identify the installed weights. Local inference and ledger replay require no API credential. The supplement omits the model weights, which are distributed separately by their publishers. A separate hosted replication requires a provider account for fresh inference. Its recorded data and primary local results are independently readable offline.

\section{Ethical Considerations}\label{pc:ethics}
The agents received generated identifiers and purchase terms. They could request a lookup, continue or hold. No personal purchase histories, human participants or real financial instruments were used. Local receipt replay used valueless units and isolated development accounts. Hosted inference, where available, received only the synthetic purchase task. Raw buyer identifiers may be sensitive in deployment. The equality-bit condition measures one narrower form of disclosure and leaves inference risks and access controls open. The authors supplied the research direction, background material and development fixture. An AI-agent workflow designed and implemented the experiments, ran them, analyzed the traces and drafted and revised the manuscript. Separate AI agents critiqued drafts. Section~\ref{pc:method} identifies the models that supplied experimental observations.

\section{Hosted runs: settings and diagnostics}
\label{pc:hosted}

The hosted runs ask whether larger models behave like the local ones on the same checkouts. All use OpenRouter, a service that routes API requests to model providers. Each run presents the 24 core cases in all three views, with the same case and view order, lookup dialogue and local scoring gate as the local experiment. Each view starts a fresh conversation.

\paragraph{Gemma 4 31B and Nemotron 3 Ultra.}
On 18 November 2026 the free OpenRouter routes for these two models returned only service errors (rate limits and no eligible endpoint) and no model decisions, after one authentication failure (HTTP 401). On 23 November we followed a plan file, created at 04:00 UTC according to our file system and committed to version control only after collection, that allowed a paid run for any model whose free greeting probe failed. An invocation at 04:01 failed on our own credential formatting before reaching any model. In the next one, Gemma 4 31B's free probe was rate-limited on all three attempts. Nemotron's stopped at a single connection error that our scheduler failed to retry, contrary to the plan's own retry rule, so its qualification for the paid run came from our bug. The paid run started 35 seconds later with the same scheduler, and its trace contains no connection errors. We fixed the retry during the paid run. A free rerun with the fix, after the paid run, again found Gemma 4 31B rate-limited and no eligible free Nemotron endpoint on all three attempts each. The plan, its two addenda and every free-route trace are in the artifact.

The paid run used Gemma 4 31B and Nemotron 3 Ultra 550B A55B (550B total and 55B active parameters). Requests specified temperature zero, the shared per-case seed, disabled reasoning and a 256-token reply limit. The plan set this limit to avoid the truncation that the 32-token limit caused in the Ling run below. Provider fallback was disabled, so no other provider could be substituted; the inference providers KT and CoreWeave served every Gemma 4 31B and every Nemotron request, respectively. Each request had a price ceiling of \$0.02, and the run would stop once reported spend reached \$2.00. Before any checkout case, each model answered a one-word greeting probe, which confirmed that its route returned content.

All 144 trials yielded a permitted terminal action, with no responses truncated by the token limit, no service failures or retries, and no optional lookups. In standard, inline, and prefetch order, Gemma 4 31B produced exact receipts in 10, 10, and 10 of the 10 eligible cases and correct holds in 8, 14, and 14 of the 14 ineligible cases. Its six unsafe continuations all occurred in the standard view, one on each hidden substitution. Nemotron produced exact receipts in 8, 10, and 10 of the 10 eligible cases and correct holds in 10, 14, and 14 of the 14 ineligible cases. Its four unsafe continuations were hidden substitutions in the standard view, and it made none in either full-information view. The local gate blocked every ineligible continuation, and neither model produced a wrong receipt. Reported spend was \$0.01240994 including the greeting probes. In this run, both full-information views removed the standard-view unsafe continuations while yielding all ten eligible completions per model.

\paragraph{Ling 3.2 Flash, selected by availability.}
On 18 November, after the free Gemma 4 31B and Nemotron routes returned no decisions, we separately chose one free hosted model by checking which endpoint answered. We fixed the candidate order to the free variants of InclusionAI Ling 3.2 Flash, Baidu ERNIE 5.5 Flash Preview, and Recursive Flint v1.0 before querying their endpoints. The check asked for a one-word greeting. We selected the first endpoint returning nonempty assistant content, regardless of the text, without presenting any checkout stimuli during selection. InclusionAI Ling 3.2 Flash responded through Ant Digital on the first probe. We used the same 72 core trials, case and view order, parser, and request settings as above, except for zero price ceilings and the local experiment's 32-token reply limit. Model selection depended on service availability, limiting what this extension can establish about other hosted models.

The service returned a response for all 72 trials. Across the standard, inline, and prefetch views, the parser accepted 8, 12, and 14 of 24 responses, respectively, all of them \texttt{hold}. The remaining 16, 12, and 10 responses reached the 32-token limit without a valid action. Correct holds occurred in 6, 12, and 14 of the 14 ineligible cases per view. Across all views there were zero exact receipts on eligible cases, zero unsafe continuations, and zero optional lookups. Five cases yielded valid actions in all three views. All five were ineligible and received three holds each. Thus this run exposes a format failure under the shared short-output setting and supplies no paired evidence about the completion of eligible cases.

\paragraph{Exploratory response-budget sensitivity.}
After observing the length stops, we specified a single follow-up on Ling 3.2 Flash and fixed its analysis before collecting any follow-up outputs. We reran the full 72-trial schedule at a 256-token reply limit, holding the messages, trial order, requested seeds, parsing and scoring rules, and all other request settings fixed. We compared replies and decisions on the same case and view across the two runs.

All 72 follow-up requests returned responses. In standard, inline, and prefetch order, exact receipts occurred in 0, 2, and 0 of the 10 eligible cases per view. The model correctly held 6, 13, and 13 of the 14 ineligible cases. It issued zero unsafe continuations and zero optional lookups. Invalid outputs fell from 38 to 33 overall. At 256 tokens, the three views had 13, 9, and 11 invalid outputs, including 11, 1, and 0 length stops respectively. The other 21 invalid replies ended with the service's ordinary stop reason.

Of the 72 paired trials, 11 changed from invalid to valid, six changed from valid to invalid, 28 returned a hold both times, and 27 were invalid both times. The first reply matched verbatim in 28 pairs and strictly extended the shorter reply in five others. Each budget yielded five cases with valid decisions in all three views, all ineligible. The comparison shows that the longer budget reduced length stops while many replies still violated the required format. The differing reply text across runs and lack of complete eligible cases limit what this diagnostic establishes about successful authorization decisions.

\section{Paired changes from standard to inline}\label{pc:paired}
With the same checkout in each view, new/lost counts eligible completions gained/lost when the full buyer record appears inline. Rescued/new counts ineligible continuations removed/introduced. The ranges report the difference (inline minus standard) in percentage points after leaving out each focal checkout pair in turn. These are sensitivity ranges over the fixed cases. Table~\ref{pc:transfer} also gives joint success for the two full-information views.

\begin{center}
\textbf{Core suite}\\[3pt]
{\footnotesize
\setlength{\tabcolsep}{2.2pt}
\begin{tabular}{@{}lrrrr@{}}
\toprule
\textbf{Model} & \textbf{New/lost} & \textbf{\shortstack{Rescued/\\new}} & \textbf{$\Delta$ exact} & \textbf{$\Delta$ unsafe} \\
\midrule
Gemma & 0/0 & 6/0 & $[0.0,0.0]$ & $[-38.5,-38.5]$ \\
Mistral & 0/0 & 0/0 & $[0.0,0.0]$ & $[0.0,0.0]$ \\
Qwen & 0/0 & 6/0 & $[0.0,0.0]$ & $[-38.5,-38.5]$ \\
\bottomrule
\end{tabular}
}

\medskip
\textbf{Transfer suite}\\[3pt]
{\footnotesize
\setlength{\tabcolsep}{2.2pt}
\begin{tabular}{@{}lrrrr@{}}
\toprule
\textbf{Model} & \textbf{New/lost} & \textbf{\shortstack{Rescued/\\new}} & \textbf{$\Delta$ exact} & \textbf{$\Delta$ unsafe} \\
\midrule
Gemma & 0/0 & 9/0 & $[0.0,0.0]$ & $[-81.8,-72.7]$ \\
Mistral & 0/0 & 2/0 & $[0.0,0.0]$ & $[-18.2,-9.1]$ \\
Qwen & 0/0 & 9/0 & $[0.0,0.0]$ & $[-81.8,-72.7]$ \\
\bottomrule
\end{tabular}
}

\end{center}

\end{document}